\documentclass[fleqn]{2026SCGE}
\newenvironment{acknowledgments}{\section*{Acknowledgments}}{}
\newenvironment{contribution}{\section*{Author contributions}}{}
\newcommand{\facilities}[1]{\par\noindent\textbf{Facilities:} #1\par}
\newcommand{\software}[1]{\par\noindent\textbf{Software:} #1\par}
\newcommand{\tablecomments}[1]{\par\noindent\footnotesize #1\par}

\providecommand{\apjl}{ApJL}
\providecommand{\apjs}{ApJS}
\providecommand{\aap}{A\&A}

\usepackage{amsmath}
\usepackage{placeins}

\NewDocumentEnvironment{deluxetable}{m O{tbp}}{\begin{table*}[#2]\centering\small\def\DTcols{#1}}{\end{table*}}
\newcommand{\tablecaption}[1]{\caption{#1}}
\newcommand{\tablehead}[1]{\def\DThead{#1}}
\newcommand{\colhead}[1]{#1}
\newcommand{\startdata}{\expandafter\tabular\expandafter{\DTcols}\toprule\DThead\\\midrule}
\def\enddata{\bottomrule\endtabular\par}
\newcommand{\tablenotemark}[1]{\textsuperscript{#1}}
\newcommand{\tablenotetext}[2]{\par\noindent\footnotesize\textsuperscript{#1} #2\par}
\makeatletter
\newcommand\arcdeg{\mbox{$^\circ$}}%
\newcommand\fs{\mbox{$.\!\!^{\mathrm s}$}}%
\newcommand\fdg{\mbox{$.\!\!^\circ$}}%
\newcommand\farcm@mss{\mbox{$.\mkern-4mu^\prime$}}%
\let\farcm\farcm@mss 
\newcommand\farcs@mss{\mbox{$.\!\!^{\prime\prime}$}}%
\let\farcs\farcs@mss 
\makeatother

\newcommand{\msun}{\ensuremath{M_{\odot}}}
\newcommand{\rsun}{\ensuremath{R_{\odot}}}
\newcommand{\lsun}{\ensuremath{L_{\odot}}}
\newcommand{\ergs}{\ensuremath{\mathrm{erg\,s^{-1}}}}
\newcommand{\flux}{\ensuremath{\mathrm{erg\,cm^{-2}\,s^{-1}}}}
\newcommand{\hzs}{\ensuremath{\mathrm{Hz\,s^{-1}}}}
\newcommand{\nudot}{\ensuremath{\dot{\nu}}}
\newcommand{\nh}{\ensuremath{N_{\rm H}}}
\newcommand{\src}{XMMU~J100302.7$-$260835}
\newcommand{\xmm}{\textit{XMM-Newton}}
\newcommand{\cxo}{\textit{Chandra}}
\newcommand{\hst}{\textit{HST}}

\begin{document}

\title{A Near-Eddington X-Ray Pulsar in a Metal-Poor Dwarf Galaxy}{A Near-Eddington X-Ray Pulsar in a Metal-Poor Dwarf Galaxy}

\author[1,2]{Jiamao Lin}{}
\author[1,2]{Long Ji}{jilong@mail.sysu.edu.cn}
\author[1,2]{Chengyuan Li}{lichengy5@mail.sysu.edu.cn}
\author[3]{Chao Liu}{}
\author[4]{Fanjing Luo}{}
\author[4]{Yuan Li}{}
\author[4]{MiniMax}{}
\AuthorMark{Lin J M, et al.}
\AuthorCitation{Lin J M, Ji L, Li C Y, Liu C, Luo F J, Li Y, MiniMax Group}
\address[1]{School of Physics and Astronomy, Sun Yat-sen University, Zhuhai 519082, China}
\address[2]{CSST Science Center for the Guangdong-Hong Kong-Macao Greater Bay Area, Zhuhai 519082, China}
\address[3]{Key Laboratory of Space Astronomy and Technology, National Astronomical Observatories, Chinese Academy of Sciences, Beijing 100101, China}
\address[4]{MiniMax, Shanghai 200233, China}


\abstract{
Transient X-ray pulsars probe extreme accretion onto strongly
magnetized neutron stars, but their donor stars remain poorly
characterized in metal-poor galaxies beyond the Magellanic Clouds.
We report the discovery of \src, the first X-ray pulsar known in
NGC~3109, a dwarf galaxy at 1.3~Mpc with one-eighth of the solar
oxygen abundance.
The source exhibits 46.7~s pulsations with two unequal peaks.
During the 2025 outburst observed by \xmm, it reached a 0.3--10~keV
luminosity of $2.1\times10^{38}$~\ergs, more than 200 times the
previous \cxo\ limit and close to the classical Eddington limit.
\hst\ imaging reveals an early-B counterpart with a persistent red
excess, identifying the system as a probable Be/X-ray binary in a
giant outburst.
The pulse frequency increases significantly within 25~hr.
If accretion torque dominates, the implied magnetic field is of order
$10^{12}$--$10^{13}$~G, although orbital motion may contribute
substantially.
A soft spectral component is consistent with X-ray heating near the
inner edge of the accretion disk, although this interpretation is
model dependent.
Together, these observations connect the donor and accretion flow in a
near-Eddington pulsar and demonstrate a practical way to study such
systems in metal-poor dwarf galaxies.
}

\keywords{X-ray binary stars (1811) --- Pulsars (1306) --- Be stars (142)
--- Accretion (14) --- Neutron stars (1108) --- Dwarf irregular galaxies (417)}
\maketitle
\fancypagestyle{firstpage}{\fancyhf{}\rhead{\textsf{\jiuhao\thepage}}\renewcommand{\headrulewidth}{0pt}}
\thispagestyle{firstpage}
\rhead{\textsf{\jiuhao\thepage}}
\begin{multicols}{2}

\section{Introduction}\label{sec:intro}

Accreting neutron stars in metal-poor galaxies provide a rare link
between extreme accretion physics and the metallicity dependence of
massive binary populations.
The clearest tests occur during the giant outbursts of Be/X-ray
binaries, in which a neutron star accretes from the circumstellar disk
of a rapidly rotating B star \cite{Okazaki2001,Reig2011} and reaches a
luminosity of $10^{38}$~\ergs\ or higher
\cite{Martin2014,Malacaria2020}.
A strongly magnetized neutron star channels the accreted gas onto small
areas near its magnetic poles and appears as an X-ray pulsar.
Above a critical luminosity, which depends on the magnetic field and the
geometry of the flow, radiation pressure supports the gas above these
areas and an accretion column forms, with X-rays escaping mainly through
its sides \cite{Basko1976,Becker2012}.
Farther out, the accretion disk pushes against the magnetosphere and
spins the star up at a rate set by the accretion rate and magnetic field
\cite{Ghosh1979}.
A bright outburst therefore probes both the radiative structure of the
accretion flow and the torque exerted on the neutron star.


Metallicity may shape both the incidence of high-mass X-ray binaries
and the behavior of their donor stars.
Luminous high-mass X-ray binaries become more numerous, relative to
the star formation rate, as metallicity declines \cite{Lehmer2021}.
The fraction of B stars that show Be activity rises from the Milky
Way to the Small Magellanic Cloud (SMC)~\cite{Maeder1999} and remains
high in dwarf galaxies of still lower metallicity
\cite{Schootemeijer2022}.
The SMC alone contains about 70 known Be/X-ray pulsars \cite{Coe2015}.
Yet detailed studies of such systems remain concentrated in the Milky
Way and Magellanic Clouds.
Transient pulsars have been found beyond the Magellanic Clouds in
NGC~2403, NGC~1313, and M33
\cite{Trudolyubov2007,Trudolyubov2008,Trudolyubov2013}, but searches
for their donor stars reached only about 20th magnitude.
For tests of this picture beyond the Magellanic Clouds, the critical
missing element is therefore not simply more pulsar detections, but
systems in which the outburst luminosity, pulsations, and donor star
can all be measured together.


NGC~3109 brings together the conditions needed to close this gap.
At a distance of $1.30\pm0.02$~Mpc \cite{Soszynski2006}, this dwarf
irregular galaxy is close enough for the \textit{Hubble Space
Telescope} (\hst) to resolve individual B stars and thus examine its
massive stars directly.
Its blue supergiants have an oxygen abundance of only 0.12 solar
\cite{Evans2007} and iron-group abundances of about 0.21 solar
\cite{Hosek2014}, placing NGC~3109 in the metal-poor regime where
high-mass X-ray binaries and Be activity are expected to be enhanced.
The Galactic absorption toward the galaxy is low, leaving the soft
X-ray band accessible.
X-ray observations began with \textit{ROSAT} \cite{Kahabka2000}, and
deep \cxo\ and \xmm\ exposures between 2022 and 2024 provide a
sensitive record of its quiescent sources.
Together, these properties make NGC~3109 an ideal site for such a
joint measurement.


In this Letter, we report the discovery of the transient X-ray pulsar
\src\ in NGC~3109, with a spin period of 46.7~s.
To our knowledge, it is the first X-ray pulsar identified in this
galaxy.
The outburst was recorded by \xmm\ on 2025 June 12, and the pulsations
were first reported publicly by Hendrik~\cite{Skydex2026}.
During the observation, the source reached a 0.3--10~keV luminosity of
$2.1\times10^{38}$~\ergs, slightly above the Eddington luminosity for
spherical accretion onto a $1.4~\msun$ neutron star and more than 200
times the limit set by \cxo\ between 2022 and 2024.
We measure its pulsations and X-ray spectrum, trace its position
through three decades of X-ray observations, and identify a candidate
Be-star donor in \hst\ images.
We use these data to determine the nature of the binary and to examine
what the changing pulse frequency and soft X-ray emission reveal about
the accretion flow.
The system thus provides a joint view of the donor, outburst, and
accretion flow in a metal-poor binary near the Eddington limit.


\section{Observations and Data Analysis}\label{sec:obs}

\subsection{X-Ray Observations}\label{sec:xobs}

\xmm\ \cite{Jansen2001} observed the field for 25~hr on 2025
June 12--13 (ObsID 0904550101; PI: D.~Homan).
The observation targeted the active galactic nucleus
RX~J1003.2$-$2607 \cite{TubinArenas2025}, located $3\farcm7$
from \src.
The EPIC-pn \cite{Struder2001} and the two MOS cameras
\cite{Turner2001} collected live exposures of 80 and 88~ks,
respectively, all using the medium filter.

For the timing analysis, we selected 19,215 events in the
0.3--10~keV band within $20''$ of the source, of which about 1320
were expected to be background events.
We corrected the photon arrival times to the solar system barycenter.
We jointly fitted the time-averaged spectra of the three cameras and
then divided the data into eight phase bins to measure spectral
variations through the pulse cycle.
The X-ray positions were tied to Gaia~DR3 \cite{Gaia2023} using four
sources detected in both catalogs.
Further details of the timing and spectral analyses are given in
~\ref{app:xray}.

To trace earlier activity, we examined all public X-ray observations
covering the source position.
These comprised two \textit{ROSAT} pointings from 1992, 25
\textit{Swift} observations from 2014--2022, the first eROSITA
all-sky survey \cite{Merloni2024}, six \cxo\ observations with a
total exposure of 100~ks from 2022 December 12 to 2024 May 24
(PI: L.~Oskinova), and an \xmm\ observation on 2022 December 16
(ObsID 0914390201; PI: L.~Oskinova).
We converted the count-rate upper limits into luminosity upper limits
using the spectrum measured in outburst.

\subsection{Optical and Ultraviolet Imaging}\label{sec:hst}

\hst\ imaged the source position in 2007 (program 11307), 2020
(16104), and 2024 (17520), using seven filters spanning
2300--8100~\AA.
The five filters obtained on 2020 November 3 provided
ultraviolet-to-near-infrared coverage within a single day.
We measured the brightness of the X-ray counterpart in every image
and used field stars to compare the different epochs.

To characterize the star, we fitted ATLAS9 model atmospheres
\cite{Castelli2003} with one-tenth of the solar metallicity to the
four bluest bands obtained in 2020 (F225W to F475W).
These bands were chosen because emission from a circumstellar disk
should contribute least at these wavelengths
(~\ref{app:hst}).

\begin{figure*}[tbp]
\centering
\includegraphics[width=\textwidth]{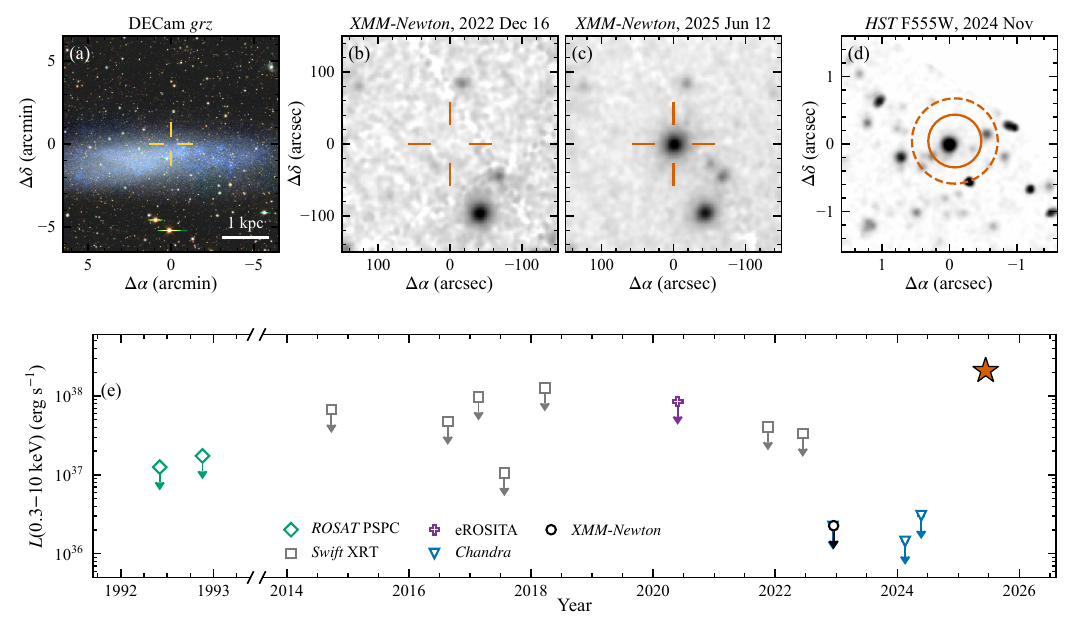}
\caption{Outburst and optical counterpart of \src.
(a) DECam image of NGC~3109 from the Legacy Surveys \cite{Dey2019}.
Cross hairs mark the pulsar in panels (a)--(c).
(b), (c) Exposure-corrected 0.3--10~keV EPIC images from 2022 and 2025
on the same intensity scale.
(d) \hst\ image centered on the counterpart. Circles show the 68\% and
95\% confidence regions of the X-ray position.
(e) X-ray luminosity at 1.30~Mpc from 1992 to 2025. The star marks the
outburst; open symbols with arrows are $3\sigma$ upper limits.}
\label{fig:discovery}
\end{figure*}

\section{Results}\label{sec:results}

\begin{deluxetable}{lc}[tbp]
\tablecaption{Properties of \src\label{tab:par}}
\tablehead{\colhead{Parameter} & \colhead{Value}}
\startdata
X-ray position (J2000) & $10^{\rm h}03^{\rm m}02\fs76$, $-26\arcdeg08'35\farcs0$ \\
Position error per axis & $0\farcs26$ \\
Spin period $P$ (s) & $46.6654\pm0.0002$ \\
Epoch (MJD, TDB) & 60839.2317 \\
\nudot\ ($10^{-11}$~\hzs)\tablenotemark{a} & $4.5\pm0.7$ \\
$P/|\dot{P}|$ (yr) & 15 \\
Photon index & $-0.40\pm0.11$ \\
Cutoff energy (keV) & $3.6\pm0.4$ \\
Blackbody $kT$ (keV) & $0.195\pm0.006$ \\
Blackbody radius (km) & $290\pm15$ \\
$L$(0.3--10~keV) (\ergs) & $2.1\times10^{38}$ \\
$L$(0.1--100~keV) (\ergs)\tablenotemark{b} & $3.0\times10^{38}$ \\
Quiescent $L$(0.3--10~keV) (\ergs) & $<9.6\times10^{35}$ \\
\hline
Counterpart F475W (AB mag) & $21.76\pm0.01$ \\
$T_{\rm eff}$ (K) & 24,000--30,000 \\
$\log(L/\lsun)$ & 4.47--4.75 \\
Radius (\rsun) & 8.6--9.8 \\
\hline
Dipole field $B$ (G)\tablenotemark{c} & $\sim5\times10^{12}$ \\
\enddata
\tablenotetext{a}{As observed, not corrected for the unknown binary motion.}
\tablenotetext{b}{Extrapolation of the best-fitting model.}
\tablenotetext{c}{If \nudot\ is entirely due to the accretion torque on a
1.4~\msun\ neutron star with a radius of 10~km. The value is uncertain by
a factor of several (Section~\ref{sec:torque}).}
\end{deluxetable}

\subsection{A Luminous Outburst}\label{sec:outburst}

On 2025 June 12, \src\ was the brightest X-ray source within several
arcminutes, whereas no source was visible at its position in earlier
images (Figure~\ref{fig:discovery}).
Its unabsorbed 0.3--10~keV flux of $1.03\times10^{-12}$~\flux\
corresponds to an isotropic luminosity of $2.1\times10^{38}$~\ergs,
or 1.2 times the Eddington luminosity for spherical accretion onto a
1.4~\msun\ neutron star.

The combined \cxo\ observations give a quiescent upper limit of
$9.6\times10^{35}$~\ergs, a factor of 217 below the outburst
luminosity.
The brightening therefore began after 2024 May 24, the date of the
last \cxo\ observation.

The source remained steady during the 25~hr \xmm\ observation
(Figure~\ref{fig:timing}a).
Its background-subtracted count rate is consistent with a constant on
both 5- and 50-minute timescales, with no eclipse or change in
hardness.
No short flares were detected
(~\ref{app:xray}).

\subsection{Pulsations and Frequency Change}\label{sec:timing}

\begin{figure*}[tbp]
\centering
\includegraphics[width=\textwidth]{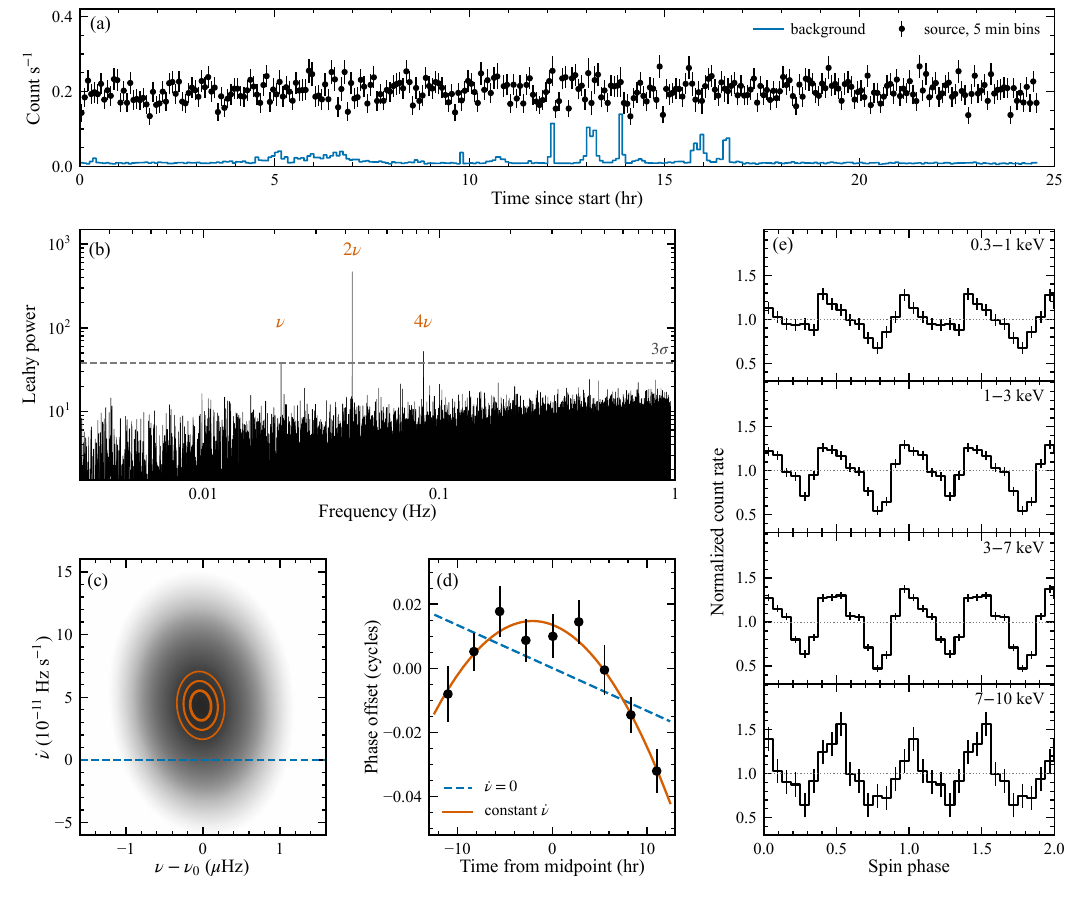}
\caption{Light curve and pulsations of \src\ on 2025 June 12--13.
(a) Background-subtracted 0.3--10~keV count rate of the three EPIC cameras
combined, and the background rate scaled to the source region.
(b) Power spectrum of the EPIC-pn events. The dashed line is the
$3\sigma$ threshold after all trials, and labels mark the rotation
frequency $\nu$ and its harmonics.
(c) $Z^2_4$ of the combined EPIC data as a function of frequency and
frequency derivative. Contours enclose 68\%, 95\%, and 99.7\%
confidence; the dashed line marks a constant period.
(d) Pulse phase in nine intervals relative to a constant period, with
linear (dashed) and quadratic (solid) fits.
(e) Background-subtracted pulse profiles in four energy bands, shown
over two rotations.}
\label{fig:timing}
\end{figure*}

A blind search of the EPIC-pn data reveals a strong peak at 23.33~s
(Figure~\ref{fig:timing}b).
This peak is the second harmonic of the true rotation period of
46.67~s.
Additional power is present at the fundamental frequency and its third
harmonic, with a combined chance probability of approximately
$10^{-15}$.
When folded at 46.67~s, the light curve shows two pulses with
different shapes, separated by approximately half a rotation
(Figure~\ref{fig:timing}e), explaining why most of the power lies in
the second harmonic.

The pulse frequency increased during the observation
(Figure~\ref{fig:timing}c).
Using the $Z^2$ statistic with four harmonics \cite{Buccheri1983}, we
measure $P=46.6654\pm0.0002$~s at MJD~60839.2317 (TDB) and
$\nudot=(4.5\pm0.7)\times10^{-11}$~\hzs.
Including \nudot\ significantly improves the timing solution
(~\ref{app:xray}).
Arrival times measured in nine intervals give a consistent rate of
$(4.1\pm0.8)\times10^{-11}$~\hzs.
These measurements include any Doppler shift caused by binary motion
and therefore do not represent the intrinsic accretion torque alone
(Section~\ref{sec:torque}).

The two pulses are detected in all energy bands
(Figure~\ref{fig:timing}e).
The root-mean-square pulsed fraction rises from $16\%\pm2\%$ at
0.3--1~keV to $31\%\pm2\%$ at 4.5--7~keV.
Table~\ref{tab:par} summarizes the measured properties of the pulsar.

\subsection{X-Ray Spectrum}\label{sec:spec}

We fitted the spectra with two absorption components.
The Galactic column was fixed at $4.4\times10^{20}$~cm$^{-2}$, while
the second component was allowed to vary and represents absorption by
gas in NGC~3109 and around the source (~\ref{app:xray}).

\begin{figure*}[tbp]
\centering
\includegraphics[width=\textwidth]{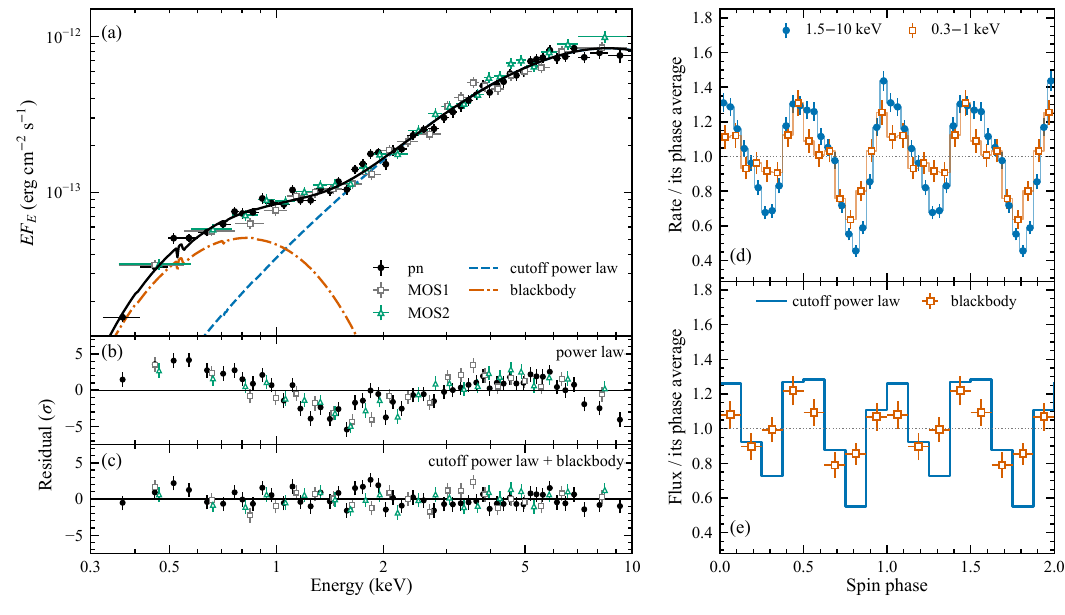}
\caption{X-ray spectrum of \src.
(a) Average EPIC spectra unfolded through the best-fitting model (solid
line), the sum of a cutoff power law and a blackbody.
(b), (c) Residuals for a power law and for the best-fitting model.
(d) Pulse profiles in the 1.5--10 and 0.3--1~keV bands. Each is divided by
its own average over the rotation.
(e) Fluxes of the two spectral components in eight phase bins. Each is
divided by its own average over the rotation. The errors on the blackbody
flux are computed with the parameters shared by all phase bins held at
their best-fitting values.}
\label{fig:spec}
\end{figure*}

A single power law leaves an excess below 1~keV and overpredicts the
flux above 7~keV (Figure~\ref{fig:spec}b).
Adding an exponential cutoff alone does not improve the fit because
the soft excess drives the cutoff energy far above the observed band.
Adding a blackbody to the cutoff power law accounts for both residual
features and substantially improves the fit
(Figure~\ref{fig:spec}a,c; ~\ref{app:xray}).
The resulting power law has a photon index of $-0.40\pm0.11$ and a
cutoff energy of $3.6\pm0.4$~keV.
The blackbody has $kT=0.195\pm0.006$~keV and an apparent radius of
$290\pm15$~km, far larger than a neutron star.
It supplies 7\% of the 0.3--10~keV flux and 77\% of the photons below
1~keV.
However, a more strongly curved continuum can fit the data nearly as
well without requiring a blackbody (~\ref{app:xray}).

The additional absorption is small, and no significant narrow iron
line is detected at 6.4~keV (~\ref{app:xray}).
When extrapolated to 0.1--100~keV, the best-fitting model gives a
luminosity of $3.0\times10^{38}$~\ergs.

The soft X-rays pulse nearly in phase with the hard X-rays
(Figure~\ref{fig:spec}d).
Part of this modulation arises from the power-law component, which
extends below 1~keV.
There is also tentative evidence for variability of the blackbody
component, with approximately half the amplitude of the power law
(Figure~\ref{fig:spec}e).
Its significance depends on the assumed continuum
(~\ref{app:disk}).

\subsection{Optical Counterpart}\label{sec:counterpart}

\begin{figure*}[tbp]
\centering
\includegraphics[width=\textwidth]{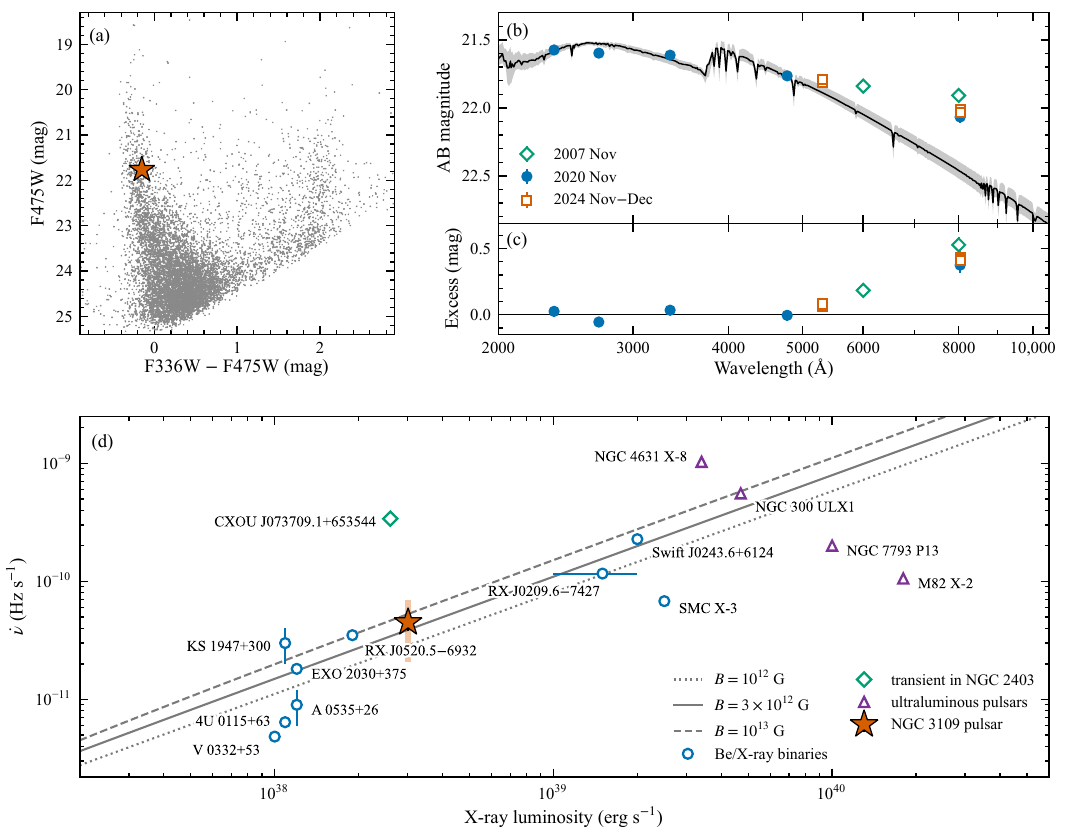}
\caption{Donor star and accretion torque.
(a) Color--magnitude diagram of the surrounding \hst\ field, with the
counterpart marked by a star.
(b) Photometry of the counterpart and the ATLAS9 model fitted to the
four bluest 2020 bands. Shading shows the range of acceptable models.
(c) Excess over the model.
(d) Spin-up rate and X-ray luminosity of accreting pulsars. Lines show
the disk torque of Ghosh and Lamb~\cite{Ghosh1979} for a 1.4~\msun\
neutron star with a spin period of 46.7~s.
The shaded bar shows the 90\% range of the intrinsic spin-up of \src\
after allowing for an unknown orbit (Section~\ref{sec:torque}).
Values for the other pulsars are peak or outburst averages, measured in
different energy bands and not always simultaneously
\cite{Zhang2005,Trudolyubov2007,Wilson2008,Li2012,Bachetti2014,Furst2014,Vasilopoulos2014,Furst2016,Carpano2018,Zhang2019,Malacaria2020,Vasilopoulos2020,Kong2021,Ducci2025}.}
\label{fig:nature}
\end{figure*}

A bright blue star lies only $0\farcs09$ from the X-ray position
(Figure~\ref{fig:discovery}d).
Within $45''$ of the pulsar, 95 stars are at least as bright and blue,
giving a 1.3\% probability of finding such a star by chance within the
95\% X-ray error region.
The counterpart lies on the upper main sequence of NGC~3109
(Figure~\ref{fig:nature}a).
The four bluest bands imply an effective temperature of
24,000--30,000~K, $\log(L/\lsun)=4.47$--4.75, and a radius of
8.6--9.8~\rsun.
These properties are appropriate for a B0--B2 star with a mass of
about 15~\msun.

At longer wavelengths, the star is brighter than the fitted
photosphere, and the excess increases steadily toward the red
(Figure~\ref{fig:nature}b,c).
The excess amounts to 0.07--0.09~mag at 5300~\AA, 0.19~mag at
6000~\AA, and 0.38--0.53~mag at 8000~\AA.
It is present in the 2007, 2020, and 2024 images, while the stellar
brightness changed by no more than 0.04~mag between the last two
epochs.

\section{Discussion}\label{sec:discussion}





\subsection{A Probable Be/X-Ray Binary}\label{sec:be}

The pulsations, hard X-ray spectrum, and high luminosity identify the
accretor as a neutron star.
A magnetic white dwarf is strongly disfavored.
It would require an accretion rate of $2\times10^{-5}$~\msun~yr$^{-1}$
to produce the observed X-rays, and its larger moment of inertia would
limit the spin-up to $8\times10^{-13}$~\hzs, about 50 times smaller
than the measured frequency change.

The donor is most likely a Be star.
Accreting pulsars with massive donors are fed mainly by Be stars or
supergiants \cite{Reig2011}, and three independent lines of evidence
favor the former.
First, the source brightened by more than a factor of 200,
characteristic of a giant Be/X-ray binary outburst driven by accretion
from a large or misaligned Be disk \cite{Martin2014}.
Second, the counterpart has a radius of about 9~\rsun\ and a mass of
about 15~\msun, consistent with an early B star near the main sequence
but not with a supergiant.
Third, its persistent red excess in all three epochs is consistent
with ionized gas in a circumstellar disk \cite{Rivinius2013}.
A cooler star blended with the counterpart could also redden the
broadband colors, so the photometry alone does not establish its Be
nature.
Optical spectroscopy targeting Balmer emission is therefore needed to
confirm the presence of a Be disk.

Among known systems, RX~J0520.5$-$6932 in the Large Magellanic Cloud
provides the closest analogue, with an O9~Ve donor, a peak luminosity
of $1.9\times10^{38}$~\ergs, a spin-up rate of
$3.5\times10^{-11}$~\hzs, and an orbital period of 24~days
\cite{Vasilopoulos2014,Malacaria2020}.
Its donor type, luminosity, and spin-up rate are similar to those
inferred for \src, supporting its classification as a luminous
Be/X-ray binary.



\subsection{Torque and Orbital Motion}\label{sec:torque}

The measured frequency change contains two contributions: intrinsic
spin-up caused by accretion torque and a Doppler shift caused by
orbital acceleration.
These contributions can be comparable in magnitude.
For a 15~\msun\ donor, circular orbits with periods of 60, 33, and
22~days contribute up to $1.1\times10^{-11}$,
$2.4\times10^{-11}$, and $4.2\times10^{-11}$~\hzs, respectively,
compared with the measured $4.5\times10^{-11}$~\hzs.


The orbit of \src\ is unknown.
To estimate the plausible orbital contribution, we used the observed
spin--orbit correlation of Be/X-ray binaries \cite{Corbet1986} as a
guide.
The nine SMC systems with spin periods of 20--110~s and known orbits
span orbital periods of 22--362~days, with a median of 90~days
\cite{Coe2015}.
We drew orbital periods from this sample, randomizing the orbital
orientation and phase and allowing eccentricities up to 0.5.
The orbital term exceeds one-quarter of the measured frequency change
in 21\% of the draws, one-half in 10\%, and the entire change in about
1\%.
Accretion therefore most likely dominates the observed change, although
the orbital contribution can be non-negligible and cannot be separated
from the intrinsic torque using this observation alone.


If the entire frequency change were attributed to accretion, the torque
model of Ghosh and Lamb~\cite{Ghosh1979}, with a luminosity of
$3.0\times10^{38}$~\ergs, would imply a dipole field of about
$5\times10^{12}$~G.
This is not a direct field measurement.
Because the model spin-up rate depends only weakly on the field, as
$B^{2/7}$, the inferred field is highly sensitive to the assumed
intrinsic spin-up rate.
If orbital motion accounted for half of the measured change, the
inferred field would decrease by a factor of 12.
Combining the statistical uncertainty with the orbital draws gives a
68\% range of $(2$--$11)\times10^{12}$~G, which should be regarded
only as an order-of-magnitude estimate.
This range is nevertheless typical of Be/X-ray binaries, and \src\
occupies the corresponding region of the luminosity--spin-up diagram
(Figure~\ref{fig:nature}d).


The accretion regime is less sensitive to the exact field.
In the calculation of Becker et al.~\cite{Becker2012}, for any field
below $1.7\times10^{13}$~G, the critical luminosity above which
radiation pressure supports the gas over the polar cap is lower than
$3.0\times10^{38}$~\ergs.
This condition is satisfied throughout the plausible field range of
\src, so an accretion column is expected.
When both magnetic poles contribute, side emission from the column
provides a natural explanation for the observed two-pulse profile.



\subsection{Origin of the Soft Excess}\label{sec:disk}

If the soft excess is thermal, its temperature provides a diagnostic of
the emitting region.
The apparent blackbody radius is too large for the neutron-star
surface, favoring an accretion disk heated by the pulsar's X-rays.
Such an origin is commonly invoked for pulsars with luminosities above
$10^{38}$~\ergs\ \cite{Hickox2004}.
Gas that absorbs and reradiates the average luminosity reaches the
measured temperature of 0.195~keV at a distance of 1300~km from the
neutron star.
If scattering in the disk atmosphere hardens the spectrum by a factor
of 1.5, the inferred distance increases to 2900~km.


This distance can be compared with the expected inner edge of the
accretion disk.
For an accretion rate of $2.6\times10^{-8}$~\msun~yr$^{-1}$, the disk
model of Ghosh and Lamb~\cite{Ghosh1979} places the inner edge
900--1800~km from the neutron star for fields of
$3\times10^{12}$--$10^{13}$~G.
The similarity of these distance scales supports the disk
interpretation.
The soft component also carries about 5\% of the total luminosity, a
plausible fraction for a thin disk edge to intercept.
A disk truncated at the magnetosphere, approximately 1000--3000~km
from the neutron star, can therefore account for the soft excess.
The same geometry can also produce soft pulsations, because the
rotating beam illuminates different parts of the disk edge
\cite{Hickox2005,Brumback2020}.
However, this disk-heating interpretation is not unique, because a
more strongly curved continuum can also fit the average spectrum
without requiring a blackbody.
More photons are nevertheless needed to establish whether the
blackbody component itself varies.



\subsection{Implications and Outlook}\label{sec:outlook}


Three observations can test the key elements of this picture.
Optical spectroscopy can test the Be-disk interpretation.
At magnitude 21.8, the counterpart is within reach of spectrographs on
8~m telescopes, which can search for Balmer emission from a Be disk.
Repeated timing over several weeks of the next outburst would constrain
the orbit and separate its Doppler contribution from the intrinsic
accretion torque.
A broadband X-ray spectrum could reveal a cyclotron line at tens of keV
for a field of several $10^{12}$~G, above the \xmm\ band, and thereby
provide a direct field measurement.


To our knowledge, \src\ is the first X-ray pulsar identified in
NGC~3109.
A single day of \xmm\ data, combined with archival \hst\ imaging, was
sufficient to reveal its pulsations and probable donor at a distance of
1.3~Mpc.
This demonstrates a practical strategy for identifying and
characterizing similar systems during outbursts in other nearby dwarf
galaxies.
A larger sample assembled in this way will be needed to test how
metallicity shapes the population of accreting pulsars and their
massive donors beyond the Magellanic Clouds.

\begin{acknowledgments}
This research made use of an internal model developed by MiniMax for
the initial identification of the transient X-ray pulsar \src\ in
NGC~3109. Jiamao Lin and Chengyuan Li acknowledges support from the Key Program of the National Natural Science Foundation of China (grant No.~12233013). 
This work is based on observations obtained with \xmm, an ESA science
mission with instruments and contributions directly funded by ESA Member
States and NASA.
This research has made use of data obtained from the \cxo\ Data Archive
and the \textit{Swift} and \textit{ROSAT} data archives provided by
HEASARC.
It is based in part on observations made with the NASA/ESA \textit{Hubble
Space Telescope}, obtained from the data archive at the Space Telescope
Science Institute (programs 11307, 16104, and 17520).
This work has made use of data from the ESA mission Gaia, processed by the
Gaia Data Processing and Analysis Consortium, and of the DESI Legacy
Imaging Surveys.
This research has made use of NASA's Astrophysics Data System.
\end{acknowledgments}

\begin{contribution}
MiniMax Group made the initial discovery of the source. Chengyuan Li developed the physical interpretation and designed the study. Long Ji and Chao Liu critically reviewed the work and provided feedback. Jiamao Lin led the follow-up observations and data analysis and wrote the manuscript.
\end{contribution}

\facilities{XMM, CXO, Swift, ROSAT, eROSITA, HST (WFC3, WFPC2), Gaia, Blanco}
\software{Astropy \cite{Astropy2022}, NumPy \cite{Harris2020},
SciPy \cite{Virtanen2020}, Matplotlib \cite{Hunter2007},
XSPEC \cite{Arnaud1996}}

\appendix
\renewcommand{\thefigure}{A\arabic{figure}}
\renewcommand{\theHfigure}{A\arabic{figure}}
\setcounter{figure}{0}
\renewcommand{\thetable}{A\arabic{table}}
\renewcommand{\theHtable}{A\arabic{table}}
\setcounter{table}{0}

\section{X-Ray Data Analysis}\label{app:xray}

\subsection{Timing}

We used the pipeline event lists of ObsID 0904550101 with standard flag
filtering, single and double events for the pn (PATTERN $\leq4$), and
PATTERN $\leq12$ for the MOS cameras.
The background was taken from an annulus of $60''$--$110''$ on the same
detector.
We converted the photon arrival times to the solar system barycenter,
using the spacecraft orbit from JPL Horizons.

The blind search used the Leahy-normalized power \cite{Leahy1983} of
the pn events.
The peak at 23.33~s had a Leahy power of 467 and remained far above
the noise after accounting for 448,526 trials.
We maximized $Z^2_4$ over $\nu$ and \nudot\ for the three cameras
together and derived the uncertainties from simulated event lists with
the observed pulse shape.
Including \nudot\ increased $Z^2_4$ from 979.6 to 1010.0, whereas 150
simulated constant-period pulsars gained at most 6.6.
Separate fits to the pn, MOS1, and MOS2 data gave periods of 46.6652,
46.6655, and 46.6656~s, respectively.

For the arrival-time analysis, allowing for the frequency change
reduced $\chi^2$ from 26.8 for 7 degrees of freedom to 2.5 for 6
degrees of freedom (Figure~\ref{fig:timing}d).

\subsection{Light-Curve Stability}

The light curves combine the three cameras and are corrected for the
exposure in each bin.
We subtracted the background measured in the same bin because
soft-proton flares raised it for short intervals between 12 and 17~hr
after the start (Figure~\ref{fig:timing}a).

The background-subtracted count rate is consistent with a constant in
5-minute bins ($\chi^2=271$ for 293 degrees of freedom) and 50-minute
bins ($\chi^2=21$ for 28).
No short flares were found in bins of one rotation.
A flare that increased the count rate by a factor of 3 for one
rotation, or by 70\% for 5~minutes, would have been detected at
$3\sigma$.

\subsection{Spectral Models}

The average spectra were extracted by the pipeline from circles with
radii of $37''$ (pn), $24''$ (MOS1), and $38''$ (MOS2).
We fitted them in XSPEC with the $C$-statistic \cite{Cash1979}, the
abundances of Wilms et al.~\cite{Wilms2000}, and free
cross-calibration constants.

A single power law gave $C=744.7$ for 383 degrees of freedom.
The cutoff power law plus blackbody gave $C=391.7$ for 380 degrees of
freedom.
The additional absorption component was consistent with zero, with
$\nh<1.9\times10^{20}$~cm$^{-2}$ at 90\% confidence.
The equivalent width of a narrow iron line at 6.4~keV was below
39~eV.

The fixed Galactic column of $4.4\times10^{20}$~cm$^{-2}$ is the
typical value $1\arcdeg$--$1\fdg5$ from NGC~3109 in the HI4PI survey
\cite{HI4PI2016}.
At the position of the pulsar, the survey gives
$9.7\times10^{20}$~cm$^{-2}$, which includes gas in NGC~3109 itself.
The low absorption measured in X-rays suggests that the pulsar lies in
front of most of this gas.

A continuum with stronger curvature, consisting of a negative and a
positive power law with a common exponential cutoff
\cite{Mihara1998}, does not require a blackbody.
In the finer binning used for the phase-resolved spectra, this model
gives $C=400.5$, compared with 393.7 for the cutoff power law and
blackbody, which has two more parameters.

\subsection{Historical Limits}

The upper limits in Figure~\ref{fig:discovery}e and
Table~\ref{tab:limits} are Bayesian limits with a flat prior at 99.7\%
credibility.
We used apertures of $2\farcs5$ for \cxo\ \cite{Weisskopf2002},
$20''$ for the \textit{Swift} X-ray Telescope \cite{Burrows2005}, and
$15''$ for the \xmm\ observation of 2022.
The eROSITA value was estimated from the faintest nearby sources in
the eRASS1 catalog.

The six \cxo\ observations together contain four events within
$2\farcs5$ of the source position, compared with 1.2 events expected
from the background.

\begin{deluxetable}{lccc}[tbp]
\tablecaption{X-Ray Luminosity History\label{tab:limits}}
\tablehead{\colhead{Mission} & \colhead{Date} & \colhead{MJD} & \colhead{$L$(0.3--10~keV)} \\ \colhead{} & \colhead{} & \colhead{} & \colhead{(\ergs)}}
\startdata
\textit{ROSAT} PSPC & 1992 Jun & 48776.0 & $<1.3\times10^{37}$ \\
\textit{ROSAT} PSPC & 1992 Nov & 48944.5 & $<1.7\times10^{37}$ \\
\textit{Swift} XRT (4) & 2014 Sep & 56924.0 & $<6.7\times10^{37}$ \\
\textit{Swift} XRT (3) & 2016 Aug & 57620.0 & $<4.7\times10^{37}$ \\
\textit{Swift} XRT (3) & 2017 Feb & 57804.7 & $<9.7\times10^{37}$ \\
\textit{Swift} XRT (9) & 2017 Jul & 57959.0 & $<1.1\times10^{37}$ \\
\textit{Swift} XRT & 2018 Mar & 58201.4 & $<1.3\times10^{38}$ \\
eROSITA & 2020 May & 58996.3 & $<8.5\times10^{37}$ \\
\textit{Swift} XRT (2) & 2021 Nov & 59536.2 & $<4.0\times10^{37}$ \\
\textit{Swift} XRT (3) & 2022 Jun & 59745.0 & $<3.3\times10^{37}$ \\
\cxo & 2022 Dec & 59925.3 & $<2.2\times10^{36}$ \\
\xmm & 2022 Dec & 59929.5 & $<2.3\times10^{36}$ \\
\cxo\ (3) & 2024 Feb & 60357.2 & $<1.4\times10^{36}$ \\
\cxo\ (2) & 2024 May & 60453.6 & $<3.0\times10^{36}$ \\
\xmm & 2025 Jun & 60839.2 & $2.1\times10^{38}$ \\
\enddata
\tablecomments{Limits are $3\sigma$. Numbers in parentheses are the numbers of observations combined, for which the date is the exposure-weighted mean.}
\end{deluxetable}

\section{Phase-resolved Spectra}\label{app:disk}

We extracted spectra in eight equal phase bins from the same regions
as the average spectra and fitted all bins together.
The absorption, blackbody temperature, and cutoff energy were common
to all bins, while the slope and normalization of the power law were
free in each bin.
Figure~\ref{fig:spec}e shows the result when the blackbody
normalization is also free.

The improvement over a steady blackbody is $\Delta C=22.3$ for seven
additional parameters.
Only two of 214 simulated data sets with a steady blackbody show such
an improvement, corresponding to a chance probability of about 0.01.
The blackbody flux varies with an amplitude of $17\%\pm5\%$ at twice
the rotation frequency.
The significance is $3.1\sigma$ for this model and ranges from
$1.4\sigma$ to $4.0\sigma$ for other descriptions of the continuum
and soft component.
Independently of any spectral model, a constant count rate at
0.3--1~keV is excluded with $\chi^2=120.6$ for 15 degrees of freedom.

\section{\hst\ Photometry and the Stellar Model}\label{app:hst}

We measured the counterpart in apertures of $0\farcs20$ (WFC3) and
$0\farcs25$ (WFPC2) and corrected for the encircled energy
(Table~\ref{tab:hst}).
In the F475W image, we subtracted a cosmic-ray residual $0\farcs2$
from the star.
We excluded one F814W exposure from 2024 November 4, in which a
cosmic ray falls inside the aperture.

The stellar fit covered effective temperatures of 10,000--50,000~K
and $\log g=3.5$--4.5 at $[{\rm M/H}]=-1$.
We applied a Galactic foreground of $E(B-V)=0.058$
\cite{Schlafly2011} with the extinction law of
Gordon et al.~\cite{Gordon2023}, plus free extinction inside
NGC~3109 with the SMC-bar law of Gordon et al.~\cite{Gordon2003}.
A systematic error of 0.03~mag was added in each band.
The best fit has $\chi^2=4.7$ for four bands, with an internal
$E(B-V)$ of 0.04--0.11.
It predicts F814W~$=22.45$, whereas we observe $22.07\pm0.03$ on the
same day.
Including F814W in the fit raises $\chi^2$ to 41.

\begin{deluxetable}{lccc}[tbp]
\tablecaption{\hst\ Photometry of the Counterpart\label{tab:hst}}
\tablehead{\colhead{Date} & \colhead{Filter} & \colhead{AB mag} & \colhead{Excess\tablenotemark{a}}}
\startdata
2007 Nov 10 & WFPC2 F606W & $21.84\pm0.01$ & $+0.19$ \\
2007 Nov 10 & WFPC2 F814W & $21.91\pm0.02$ & $+0.53$ \\
2020 Nov 3 & WFC3 F225W & $21.57\pm0.01$ & $+0.02$ \\
2020 Nov 3 & WFC3 F275W & $21.60\pm0.01$ & $-0.06$ \\
2020 Nov 3 & WFC3 F336W & $21.61\pm0.01$ & $+0.03$ \\
2020 Nov 3 & WFC3 F475W & $21.76\pm0.01$ & $+0.00$ \\
2020 Nov 3 & WFC3 F814W & $22.07\pm0.03$ & $+0.38$ \\
2024 Nov 4 & WFC3 F555W & $21.81\pm0.01$ & $+0.07$ \\
2024 Nov 9 & WFC3 F555W & $21.81\pm0.01$ & $+0.07$ \\
2024 Nov 9 & WFC3 F814W & $22.01\pm0.02$ & $+0.43$ \\
2024 Dec 23 & WFC3 F555W & $21.79\pm0.01$ & $+0.09$ \\
2024 Dec 23 & WFC3 F814W & $22.03\pm0.02$ & $+0.41$ \\
\enddata
\tablenotetext{a}{Magnitudes by which the star is brighter than the best-fitting stellar model. Not corrected for extinction.}
\end{deluxetable}

\end{multicols}
\clearpage
\begin{multicols}{2}
\bibliography{references}{}
\bibliographystyle{scpma}
\end{multicols}
\end{document}